\documentclass[
aps,%
12pt,%
final,%
notitlepage,%
oneside,%
onecolumn,%
nobibnotes,%
nofootinbib,%
superscriptaddress,%
noshowpacs,%
centertags]%
{revtex4}
\usepackage{amsmath}
\usepackage{slashed}

\begin{document}

\title{Radiative Corrections to Neutrino Energy in the Open Quantum Systems Framework}

\author{Vladislav Motovilov}
\email{motovilovva@my.msu.ru}
\affiliation{%
	Department of Theoretical Physics, Faculty of Physics, Lomonosov Moscow State University, 119992 Moscow, Russia
}

\author{Konstantin Stankevich}
\email{kl.stankevich@physics.msu.ru}
\affiliation{%
	Department of Theoretical Physics, Faculty of Physics, Lomonosov Moscow State University, 119992 Moscow, Russia
}


\author{Alexander Studenikin}
\email{studenik@srd.sinp.msu.ru}
\affiliation{%
	Department of Theoretical Physics, Faculty of Physics, Lomonosov Moscow State University, 119992 Moscow, Russia
}
\affiliation{%
	Department of Physics of Particles and Extreme States of Matter, Faculty of Physics, Lomonosov Moscow State University, 119992 Moscow, Russia
}
\affiliation{  Branch of Lomonosov Moscow State University in Sarov, 607328 Russia} 
   \affiliation{ National Centre for Physics and Mathematics, Sarov 607182, Russia}

\begin{abstract}
Within the open quantum systems framework, we study the coherent part of the evolution of neutrinos interacting with a bosonic environment. We show that this coherent part contains a correction to the free neutrino Hamiltonian, which has both vacuum and thermal contributions. We treat the case of pseudoscalar neutrino interaction exactly.
\end{abstract}

\maketitle

\section{Introduction}

The theory of open quantum systems provides a natural framework for describing neutrino quantum decoherence. Neutrino flavor states are treated as coherent superpositions of mass eigenstates and are therefore described by pure quantum states. However, when neutrinos interact, for example, with external quantum fields, such a state in general cannot stay pure because of decoherence. In this case, the neutrino state has to be described by a density matrix, and its dynamics by the Lindblad master equation \cite{Lindblad1976,Gorini1976,BreuerPetruccione2007}. This equation gives a general way to describe dissipative quantum dynamics, but the specific form of the Lindblad operators and of the corresponding decoherence rates must be determined by the underlying microscopic interaction.

In our previous works, we have developed the open-systems formalism based on quantum field theory for neutrino evolution accounting for the process of neutrino quantum decoherence. In particular, we derived a generalized Lindblad master equation for neutrino evolution in an external environment \cite{StankevichStudenikin2020, StankevichStudenikinVyalkov2025, StankevichStudenikinVyalkov2026}. The present work extends these studies and addresses another important aspect of the dynamics of an open neutrino system. Namely, we consider neutrino decoherence induced by neutrino decay and extend the previously developed approach by including the coherent contributions to the Lindblad evolution equation, which were neglected in the earlier analysis. This allows us to study the interplay of the coherent and dissipative dynamics and to obtain a complete description of a neutrino evolution in the presence of the decay-induced decoherence.

\section{Neutrino radiative decay}

We will consider the interaction between neutrino $\nu$ with boson field $A_\alpha$ of the following form
\begin{gather}
H_I(t) = \int d^3x j_{\alpha}(x) A^{\alpha}(x), \label{eq:int}
\end{gather}
where \(j_\alpha = \bar{\nu}(x)\Lambda_\alpha\nu(x)\) is the neutrino current, and \(\Lambda_\alpha\) is the interaction vertex, which includes the coupling constant.

In our previous work \cite{StankevichStudenikinVyalkov2025}, we showed that the dissipative part of the Lindblad equation for neutrino density matrix is determined by the widths for neutrino state $i$ decay into a lighter neutrino $j$ and a light boson with mass $m_a$, together with the rates for the corresponding inverse process:
\begin{gather}
\Gamma_i^\text{dec}=\sum_{j+}\int dk\,dq\,(1+N(\omega))\frac{(2\pi)^4\delta^{(4)}(p-q-k)U^\text{dec}_{ij}}{2E_{i\boldsymbol{p}}}, \nonumber\\
\Gamma_i^\text{in}=\sum_{j-}\int dk\,dq\,N(\omega)\frac{(2\pi)^4\delta^{(4)}(p+k-q)U^\text{in}_{ij}}{2E_{i\boldsymbol{p}}},\label{eq:initwidths}
\end{gather}
where we used the shorthand notation for the integrals $\int dk \equiv \int \frac{d^3 k}{2(2\pi)^3 \omega}$ and $\int dq \equiv \int \frac{d^3 q}{2(2\pi)^3 E_{j\boldsymbol{q}}}$ and sums $\sum_{j+} \equiv \sum_{j:\{m_i > m_j + m_a\}}, \ \sum_{j-} \equiv \sum_{j:\{m_i < m_j - m_a\}}$, $U^\text{dec}_{ij} \equiv \bar u_{i\mathbf{p}}\Lambda_\alpha u_{j\mathbf{q}}\,\bar u_{j\mathbf{q}}\Lambda_\beta u_{i\mathbf{p}}P^{\alpha\beta}$ and $U^\text{in}_{ij} \equiv \bar u_{i\mathbf{p}}\Lambda_\beta u_{j\mathbf{q}}\,\bar u_{j\mathbf{q}}\Lambda_\alpha u_{i\mathbf{p}}P^{\alpha\beta}$ are matrix elements of corresponding processes($
P_{\alpha\beta} \equiv \sum_{\lambda}
e_{\alpha}^{\lambda}(k)\,e_{\beta}^{\lambda}(k)$ is a sum over polarizations of the field    $A_\alpha$\cite{StankevichStudenikinVyalkov2025}). We use the superscripts \(\mathbf{dec}\) and \(\mathbf{in}\) to denote processes that decrease and increase the population of the neutrino state under consideration, respectively, $N(\omega)$ is the Bose-Einstein distribution of the thermal environment energy $\omega$
\begin{gather}
    N(\omega) = \frac{1}{e^{\beta(\omega-\mu)}-1} \label{eq:BE}
\end{gather}
with chemical potential $\mu$ and temperature $T = \beta^{-1}$.

It should be noted that this result was obtained by retaining only the positive-frequency(with annihilation operator $a^s_\textbf{p}$) component in the neutrino field expansion
\begin{gather}
\nu(x) =
\int \frac{d^3 p}{(2\pi)^3}
     \frac{1}{\sqrt{2E_{\boldsymbol{p}}}}
     \sum_s \left(
         a_{\mathbf{p}}^s u^s(p) e^{-ip \cdot x}
         + b_{\mathbf{p}}^{s\dagger} v^s(p) e^{ip \cdot x}
     \right). \label{eq:nu}
\end{gather}

Including the negative-frequency component of the neutrino field introduces additional diagrams involving antineutrino states. The width \(\Gamma^\text{dec}\) then receives contributions from both neutrino decay and neutrino–antineutrino annihilation into a light boson. Likewise, \(\Gamma^\text{in}\) receives contributions from both neutrino absorption and boson decay into a neutrino–antineutrino pair. Both additional processes are kinematically allowed for the massive boson considered here.

\begin{gather}
    \Gamma_i^\text{dec}=\sum_{j+}\int dk\,dq\,(1+N(\omega))\frac{(2\pi)^4\delta^{(4)}(p-q-k)U^\text{dec}_{ij}}{2E_{i\boldsymbol{p}}} +  \nonumber\\
    + \sum_{ja}\int dk\,dq\,(1+N(\omega))\frac{(2\pi)^4\delta^{(4)}(p+q+k)V^\text{dec}_{ij}}{2E_{i\boldsymbol{p}}}, \nonumber \\
    \Gamma_i^\text{in}=\sum_{j-}\int dk\,dq\,N(\omega)\frac{(2\pi)^4\delta^{(4)}(p+k-q)U^\text{in}_{ij}}{2E_{i\boldsymbol{p}}} + \nonumber \\
    + \sum_{ja}\int dk\,dq\,N(\omega)\frac{(2\pi)^4\delta^{(4)}(p+q-k)V^\text{in}_{ij}}{2E_{i\boldsymbol{p}}}, \label{eq:fullwidths}
\end{gather}
where $V^\text{dec}_{ij} \equiv \bar u_{i\mathbf{p}}\Lambda_\alpha \upsilon_{j\mathbf{q}}\,\bar \upsilon_{j\mathbf{q}}\Lambda_\beta u_{i\mathbf{p}}P^{\alpha\beta}$ and $V^\text{in}_{ij} \equiv \bar u_{i\mathbf{p}}\Lambda_\beta \upsilon_{j\mathbf{q}}\,\bar \upsilon_{j\mathbf{q}}\Lambda_\alpha u_{i\mathbf{p}}P^{\alpha\beta}$ are matrix elements of corresponding processes with antineutrino. Sum over $ja$ here denotes $\sum_{ja} \equiv \sum_{j:\{m_a > m_i + m_j\}}$.

\section{RADIATIVE CORRECTION TO NEUTRINO HAMILTONIAN}

It can be shown that the rates \(\Gamma^\text{dec}\) and \(\Gamma^\text{in}\) determine the imaginary part of the neutrino self-energy \cite{Weldon1983}:
\begin{gather}
    \text{Im}\,\mathcal{M}_{i}(\mathbf p) = -E_{i\boldsymbol{p}}(\Gamma^\text{dec}_i+ \Gamma^\text{in}_i). \label{eq:IM}
\end{gather}

The real part of the neutrino self-energy is therefore expected to yield a correction to the free neutrino Hamiltonian $\delta H$:
\begin{gather}
    \text{Re}\,\mathcal{M}_{i}(\mathbf p) = 2E_{i\boldsymbol{p}}\delta H_{i}\,. \label{eq:RE}
\end{gather}

Using the Kramers–Kronig relations, we can obtain the real part of the neutrino self-energy from its imaginary part and thereby relate the correction to the free neutrino Hamiltonian to the rates \(\Gamma^\text{dec}\) and \(\Gamma^\text{in}\):
\begin{gather}
    \text{Re}\,\mathcal{M}_{i}(p_0,\mathbf p) = \frac{1}{\pi}\,\text{p.v.}\!\int dp_0'\,\frac{\text{Im}\,\mathcal{M}_{i}(p_0',\mathbf p)}{p_0'-p_0}. \label{eq:KK}
\end{gather}

In the widths, the energy of the external neutrino enters only through the energy delta function. Writing $(2\pi)^4\delta^{(4)}(p-q\mp k)=(2\pi)^3\delta^3(\mathbf p-\mathbf q\mp\mathbf k)\,2\pi\delta(p_0-E_{j\boldsymbol{q}}\mp\omega)$, we have
\begin{gather}
\Gamma^\text{dec}(p_0)=\sum_{j}\int dk\,dq\,(1+N(\omega))\frac{(2\pi)^3\delta^{(3)}(p-q-k) U^\text{dec}_{ij}}{2E_{i\boldsymbol{p}}}2\pi\delta(p_0-E_{j\boldsymbol{q}}-\omega) +  \nonumber\\
    + \sum_{j}\int dk\,dq\,(1+N(\omega))\frac{(2\pi)^3\delta^{(3)}(p+q+k)V^\text{dec}_{ij}}{2E_{i\boldsymbol{p}}}2\pi\delta(p_0+E_{j\boldsymbol{q}}+\omega),
\label{eq:Gp0}
\end{gather}
and analogous for $\Gamma^\text{in}(p_0)$. Here the remaining factors are taken at their on-shell values. Note that the sum over $j$ is not restricted: for a given $j$ the delta function may vanish at $p_0=E_{i\boldsymbol{p}}$, but it is satisfied at some other value of $p_0'$ in the integral \eqref{eq:KK}. 

Substituting \eqref{eq:IM} with \eqref{eq:Gp0} into \eqref{eq:KK} we obtain that neutrino Hamiltonian correction $\delta H$ has such a form:
\begin{align}
    \delta H_i = (H_{LS})_i + (H_{SS})_i
\end{align}
where we introduce notations

\begin{gather}
    (H_{LS})_i = \sum_{i,j}\text{p.v.}\int\frac{d^3k}{64\pi^3\omega E_{i\boldsymbol{p}}}\frac{U^\text{dec}_{ij}(p, p-k)}{E_{j\boldsymbol{q}}(\boldsymbol{p}-\boldsymbol{k})(E_{i\boldsymbol{p}}-\omega-E_{j\boldsymbol{q}}(\boldsymbol{p}-\boldsymbol{k}))} - \nonumber \\
    - \sum_{i,j}\text{p.v.}\int\frac{d^3k}{64\pi^3\omega E_{i\boldsymbol{p}}}\frac{V^\text{dec}_{ij}(p, k-p)}{E_{j\boldsymbol{q}}(\boldsymbol{k}-\boldsymbol{p})(E_{i\boldsymbol{p}}+\omega+E_{j\boldsymbol{q}}(\boldsymbol{k-p}))}, \label{eq:LS}
\end{gather}    
\begin{gather}    
    H_{SS})_i = \sum_{i,j}\text{p.v.}\int \frac{d^3k}{64\pi^3\omega E_{i\boldsymbol{p}}}N(\omega)\cdot\Big[ \frac{U^\text{in}_{ij}(p,p+k)}{E_{j\boldsymbol{q}}(\boldsymbol{p}+\boldsymbol{k})(E_{i\boldsymbol{p}}+\omega-E_{j\boldsymbol{q}}(\boldsymbol{p}+\boldsymbol{k}))} + \nonumber \\
    + \frac{U^\text{dec}_{ij}(p,p-k)}{E_{j\boldsymbol{q}}(\boldsymbol{p}-\boldsymbol{k})(E_{i\boldsymbol{p}}-\omega-E_{j\boldsymbol{q}}(\boldsymbol{p}-\boldsymbol{k}))} \Big] - \nonumber \\
    - \sum_{i,j}\text{p.v.}\int \frac{d^3k}{64\pi^3\omega E_{i\boldsymbol{p}}}N(\omega)\cdot\Big[ \frac{V^\text{in}_{ij}(p,k-p)}{E_{j\boldsymbol{q}}(\boldsymbol{k-p})(E_{i\boldsymbol{p}}+\omega-E_{j\boldsymbol{q}}(\boldsymbol{k-p}))} + \nonumber \\
    + \frac{V^\text{dec}_{ij}(p,k-p)}{E_{j\boldsymbol{q}}(\boldsymbol{k-p})(E_{i\boldsymbol{p}}-\omega-E_{j\boldsymbol{q}}(\boldsymbol{k-p}))} \Big]. \label{eq:SS}
\end{gather}
where we use $E_{j\boldsymbol{q}}(\boldsymbol{p\pm k}) = \sqrt{m_j^2 + (\boldsymbol{p}\pm\boldsymbol{k})^2}$.

This form of $\delta H$ is easily obtained by separating the terms that contain the distribution $N(\omega)$ from those that do not. As seen from \eqref{eq:LS}, $H_{LS}$ does not depend on temperature, since it does not contain the Bose--Einstein distribution $N(\omega)$, and corresponds to the vacuum to the Hamiltonian. In the literature, this kind of energy correction is the analogue of the Lamb shift (LS). The second contribution contains $N(\omega)$ and depends on temperature. It corresponds to the interaction of neutrinos with real bosons of the environment, also at the one-loop level, and is the analogue of the Stark shift (SS). We note that corrections of this kind (Lamb and Stark shifts) also appear in the QED of open systems \cite{BreuerPetruccione2007}.

\section{THE CASE OF INTERACTION WITH
PSEUDOSCALAR FIELD}

Now we consider a particular case and make explicit calculations for the interaction of neutrinos with a pseudoscalar field a. This choice is motivated by the fact that such fields are especially relevant in the context of new physics(e.g. axion-like particles, majorons).
We assume that the interaction of neutrinos with pseudoscalar field with mass $m_a$ is described by
\begin{gather}
    H_I(t) = i\int d^3xa(x)\sum_{i\neq j}g_{ij}\bar\nu_i(x)\gamma_5\nu_j(x) ,
\end{gather}
which is a special case of the general interaction \eqref{eq:int} with $\Lambda_\alpha = g\gamma_5$. 

\subsection{The vacuum contribution and neutrino mass
renormalization}

Consider the Lamb shift in more detail. This integral is ultraviolet divergent and therefore needs to be regularized. We showed before that the correction to the Hamiltonian is directly related to the neutrino mass operator \eqref{eq:RE}. So the divergence of the Lamb shift means that the mass operator is divergent too. This means that we are dealing with neutrino mass renormalization. To make it, we first have to go from the three-dimensional integral in \eqref{eq:LS} to a four-dimensional one. It turns out that this three-dimensional integral can be expressed through four-dimensional integrals as follows
\begin{gather}
    (H_{LS})_{ij} = -\frac{1}{2\cdot E_{i\boldsymbol{p}}}\frac{g^2_{ij}}{8} \int\frac{d^4k}{(2\pi)^4}\frac{\slashed{q} + m_j}{[(p-k)^2-m^2_a+i\varepsilon][k^2-m_j^2+i\varepsilon]}, \label{eq:ls}
\end{gather}
where for brevity we used the notation $(H_{LS})_i \equiv \sum_{j}(H_{LS})_{ij}$.

In dimensional regularization, this four-dimensional integral is equal to \cite{Weber2009}
\begin{gather}
I(\mathbf{p}, m^2, m_a^2)
= \left[ I_1(m^2, m_a^2) \, \slashed{p} + I_0(m^2, m_a^2) \, m \right]_{p_0 = E_{\boldsymbol{p}}}, \label{eq:I}
\end{gather}
where the integrals $I_0$ and $I_1$ are
\begin{widetext}
\begin{align}
I_0(m^2, m_a^2)
= -\frac{g^2}{(4\pi)^2} \Bigg[
& \frac{2}{\varepsilon} - \gamma_E + \ln(4\pi) - \ln\frac{m^2}{\mu^2} + 2 - \frac{1}{2} \frac{m_a^2}{m^2} \ln\frac{m_a^2}{m^2} \nonumber \\
& - 2 \sqrt{\frac{m_a^2}{m^2} \left( 1 - \frac{1}{4} \frac{m_a^2}{m^2} \right)} \arctan \sqrt{\frac{m_a^2 / (4m^2)}{1 - m_a^2 / (4m^2)}} \Bigg],
\end{align}
\begin{align}
I_1(m^2, m_a^2)
= -\frac{g^2}{(4\pi)^2} \Bigg[
& \frac{1}{2} \left( \frac{2}{\varepsilon} - \gamma_E + \ln(4\pi) \right) - \frac{1}{2} \ln \frac{m^2}{\mu^2} \nonumber \\
& + \frac{3}{2} - \frac{1}{2} \frac{m_a^2}{m^2} - \left( \frac{m_a^2}{m^2} - \frac{1}{4} \frac{m_a^4}{m^4} \right) \ln \frac{m_a^2}{m^2} \nonumber \\
& - \left( 2 - \frac{m_a^2}{m^2} \right) \sqrt{\frac{m_a^2}{m^2} \left( 1 - \frac{1}{4} \frac{m_a^2}{m^2} \right)} \arctan \sqrt{\frac{m_a^2 / (4m^2)}{1 - m_a^2 / (4m^2)}} \Bigg].
\end{align}
\end{widetext}
Here we introduced the scale factor $\mu^{4-d}$ to keep the coupling constant $g$ dimensionless. Thus, $H_{LS}$ has the form

\begin{align}
    (H_{LS})_{ij} = -\frac{1}{16E_{i\boldsymbol{p}}}I(p,m^2_j,m^2_a) \equiv -\frac{1}{16E_{i\boldsymbol{p}}}I_j(p).
\end{align}

Our goal is to remove the divergence from $H_{LS}$ by choosing the right counterterm. To construct it, we need to choose the corresponding renormalization constants $Z_2$ and $Z_m$ for each field $\nu_i(x)$ and each neutrino mass $m_i$, respectively:
\begin{gather*}
    \nu_{Ri}(x) \equiv (Z^{-1/2}_2)_{ij}\nu_{0j}(x), \ (m_R)_{ij} \equiv (Z^{-1}_m)_{ik}(m_0)_{kj}, \\
    (Z_{2,m})_{ij} \equiv \delta_{ij} + (\delta Z_{2,m})_{ij},
\end{gather*}
where we introduced the matrices of renormalization constants $(Z_{2,m})_{ij}$ and the neutrino mass matrices $m_{ij}$. By construction, the mass matrix is diagonal, $m_{ij} = \delta_{ij}m_i$, and we also look for the matrices of renormalization constants $(Z_{2,m})_{ij}$ in diagonal form.

The renormalization constants are chosen so that the renormalized neutrino propagator $D_\text{R}(p)$, which includes quantum corrections, is finite. Using the definition of the propagator, we write in matrix form the relation between the renormalized neutrino propagator and the bare one $D_\text{bare}(p)$:
\begin{gather}
    iD_\text{R}(p) = Z^{-1/2}_2iD_\text{bare}(p)(Z^{-1/2}_2)^\dagger = iS + \text{loop} = \label{eq:canc} \\ \nonumber
    = iS + iSi\Big(\delta Z_2\slashed{p} - (\delta Z_m+\delta Z_2)m_R + \Sigma(p)\Big)iS, 
\end{gather}
where $S_{ij} = \frac{\delta_{ij}}{\slashed{p} - m_{iR}}$ is a diagonal matrix and $\Sigma(p)$ is related to the "sandwiched" mass operator $\mathcal{M}(p)$ as follows
\begin{gather}
    \mathcal{M}_i(p) = \bar{u}_i(p)\Sigma_{ii}(p)u_i(p) = 2m_i\Sigma_{ii}(p), \label{MandS}
\end{gather}
where we have used $\bar{u}_iu_i = 2m_i$. Since the matrices $(Z_{2,m})_{ij}$ and $m_{ij}$ are diagonal, only the diagonal elements survive in \eqref{eq:canc}, and we obtain the condition for the cancellation of divergences for each component:
\begin{gather}
    (\delta Z_2)_{ii}\slashed{p} - (\delta Z_2+\delta Z_m)_{ii}m_{iR} + \frac{1}{2m_{iR}}\mathcal{M}^\text{div}_{i}(p) = 0. \label{eq:15}
\end{gather}

According to the relation \eqref{eq:RE}, we find the relation between the divergent part of the neutrino self-energy $\mathcal{M}^\text{div}$ and the Lamb shift:
\begin{gather}
    \mathcal{M}^{\text{div}}_i(p) = \text{Re}\mathcal{M}_i(p) =  2E_{i\boldsymbol{p}}\sum_j(H_{LS})^\text{div}_{ij}. \label{eq:16}
\end{gather}
Here we use the fact that imaginary part of neutrino mass operator is finite, because it's expressed through the decay and absorption widths which are finite. We also assume here that the Stark shift integral converges. Later we will see that this is indeed the case. Substituting \eqref{eq:16} into \eqref{eq:15}, we find $\delta_2$ and $\delta_m$ in the $\overline{MS}$ scheme:
\begin{align}
    (\delta Z_2)_{ii} = \sum_{j}\frac{g_{ij}^2}{64\pi^2}\cdot\Big(\frac{2}{\varepsilon} - \gamma_E + \ln4\pi \Big), \nonumber \\
    (\delta Z_m)_{ii} = -\frac{3}{2}\sum_{j}\frac{g_{ij}^2}{64\pi^2}\cdot\Big(\frac{2}{\varepsilon} - \gamma_E + \ln4\pi \Big).
\end{align}

Then, for the renormalized mass of the $i$th state, we have
\begin{equation}
    m_{i} = m_{iR}(1+(\delta Z_m)_{ii}) = m_{iR}\Big(1 -\frac{3}{128\pi^2}\Big(\frac{2}{\varepsilon} - \gamma_E + \ln4\pi \Big)\cdot\sum_jg^2_{ij}\Big).
\end{equation}

The physical mass $m_{iP}$ also contains the finite contribution of $\text{Re}\mathcal{M}_i$:
\begin{gather}
    m_{iP} = m_{iR}(\mu = m_i) + \frac{1}{2m_{iR}}(\text{Re}\,\mathcal{M}_{i})^\text{conv}(\slashed{p} = m_{iR}) = \\ \nonumber
    = m_{iR}(\mu = m_i) -\frac{1}{8m_{iR}}\sum_jI^\text{conv}_{j}(\slashed{p} = m_{iR}),
\end{gather}
where $I^\text{conv}$ contains only the finite part of the integral $I$ \eqref{eq:I}.

\subsection{Thermal contribution}

We now discuss the Stark correction \eqref{eq:SS}. It converges at high energies because of the exponential factor in the Bose--Einstein distribution. For the same reason, however, the Stark integral cannot be computed analytically at arbitrary temperature. We therefore consider a specific limiting case. We are interested in the high-temperature limit $T \gg m_i, m_a$. To simplify the derivation, we first also assume $T \gg |\boldsymbol{p}|$ (the applicability of the result to hard neutrinos with $E_{\boldsymbol{p}} \gtrsim T$ is discussed below). Accordingly, we split the integration over $\omega$ in \eqref{eq:SS} into three characteristic regions:

    1) $\omega-\mu \ll T \to N(\omega) \sim T/(\omega-\mu) \to h_{SS} \sim T$;
    
    2) $\omega-\mu \gg T \to N(\omega) \sim \exp\{-(\omega-\mu)/T\}  \to h_{SS} \to 0$;
    
    3) $\omega-\mu \sim T \gg |\boldsymbol{p}|,m$.

Here we used the same notation as in the analysis of the Lamb shift: $(H_{SS})_i \equiv \sum_{j} (H_{SS})_{ij}$.

Let us consider the last case in more detail. Since $\omega \gg |\boldsymbol{p}|,m$, we can use the approximations
\begin{gather*}
    E_{\boldsymbol{p}} + \omega - E_{\boldsymbol{q}} \approx E_{\boldsymbol{p}} - |\boldsymbol{p}|\cos\theta \equiv a, \\
    E_{\boldsymbol{p}} - \omega - E_{\boldsymbol{q}} \approx E_{\boldsymbol{p}} - 2\omega + |\boldsymbol{p}|\cos\theta
\end{gather*}

Then $h_{SS}$ has the following structure:
\begin{gather*}
    H_{SS} = H^+_{SS} + H^-_{SS}, \\
    H^+_{SS} \sim -\int^\infty_0\omega d\omega N(\omega)\frac{\omega(\gamma^0 - \boldsymbol{\gamma n})}{\omega a} \sim -\int d\omega \omega N(\omega) = -\frac{\pi^2}{6}T^2, \\
    H^-_{SS} \sim -\int^\infty_0\omega d\omega N(\omega)\frac{\omega(\gamma^0 - \boldsymbol{\gamma n})}{\omega(-2\omega)} \sim \int d\omega N(\omega),
\end{gather*}
i.e., the contribution $H^-_{SS} \sim T$ is suppressed compared with $H^+_{SS} \sim T^2/a$ for $T \gg E_{\boldsymbol{p}}$. Thus, the main contribution to the integral comes from bosons with energy $\omega \sim T$, which agrees with the assumption that the environment is in equilibrium. Finally, we obtain the following expression for the Stark correction:
\begin{align}
    &(H_{SS})_i = -\frac{g^2T^2}{128\cdot6\pi^2}\int d\Omega\frac{\gamma^0 - \boldsymbol{\gamma n}}{E_{\boldsymbol{p}} - |\boldsymbol{p}|\cos\theta} \sim -\frac{g^2T^2}{E_{i\boldsymbol{p}}}
\end{align}

It follows directly that the total thermal correction scales as $H_{SS} \sim T^2$. We stress that the structure $\gamma^0 - \boldsymbol{\gamma n}$ is not Lorentz invariant: the thermal contribution describes a modification of the neutrino dispersion relation in the medium (an effective thermal mass $m_T^2 \propto g^2T^2$), not a correction to a Lorentz-invariant mass. This is typical for fermions in a hot plasma \cite{Weldon1982, LeBellac1996}. We also note that the same high-temperature behavior holds for a scalar environment \cite{Nieves2022, Babu2019}.

\section{CONCLUSIONS}

Using the open quantum systems framework, we examined the coherent component of neutrino evolution in a thermal environment. The dissipative part of the evolution describes the incoherent processes (such as neutrino decay) while the coherent part leads to the correction to the free neutrino Hamiltonian.

We showed that the Hamiltonian correction consists of two physically different contributions: the vacuum Lamb shift, which leads to neutrino mass renormalization, and the temperature-dependent Stark shift, which contributes to the effective neutrino mass. For the interaction with a pseudoscalar field, these contributions were studied explicitly. In the high-temperature limit, we found that the thermal correction depends quadratically on temperature: $H_{SS}\sim T^2$.

In addition, we established that the coherent and dissipative parts are related through the same neutrino self-energy in the medium: its imaginary part is related to the neutrino decrease and increase widths, and its real part is related to the neutrino Hamiltonian correction. This means that both parts belong to a single description and, in general, must be taken into account together.

\section*{Acknowledgement}
This work is supported in the framework of the State
project “Science” by the Ministry of Science and Higher
Education of the Russian Federation under the contract
075-15-2024-541.


\bibliography{icppa_refs}

\end{document}